\documentclass[aps,prd,twocolumn,superscriptaddress,nofootinbib,floatfix]{revtex4-2}
\usepackage{amsmath,amssymb,bm}
\usepackage{graphicx}
\usepackage{booktabs}
\usepackage{xcolor}
\usepackage[colorlinks=true,linkcolor=blue!60!black,citecolor=blue!60!black,urlcolor=blue!60!black]{hyperref}

\newcommand{\pd}{\partial}
\newcommand{\eps}{\epsilon}
\newcommand{\Dphi}{\Delta_\phi}
\newcommand{\ord}[1]{\mathcal{O}(\partial^{#1})}
\newcommand{\pFour}{\ord{4}}
\newcommand{\pFourW}{\mathcal{O}_{W_1}(\partial^4)}
\newcommand{\LPAL}{\mathrm{LPA}_L}
\newcommand{\rW}{r_{\mathrm{W}}}
\newcommand{\rE}{r_{\mathrm{E}}}

\newcommand{\DSTARPMSW}{3.50}                   
\newcommand{\DSTARPMSE}{3.52}                   
\newcommand{\DSTARFIXW}{3.48\text{--}3.65}      
\newcommand{\DSTARFIXE}{3.49\text{--}3.65}      
\newcommand{\DLQ}{3.51^{+0.14}_{-0.03}}         
\newcommand{\ETADL}{0.49^{+0.03}_{-0.14}}       
\newcommand{\NUDL}{0.33}                       

\newcommand{\DEND}{4.08\text{--}4.15}           
\newcommand{\ETAEND}{0.29\text{--}0.31}
\newcommand{\DPHIEND}{0.2}

\newcommand{\DETAZERO}{6.29}

\newcommand{\THGFRG}{-3.60(2)}

\begin{document}

\title{Lower critical dimension of the isotropic Lifshitz point\\ from the functional renormalization group}

\author{Konrad Kockler}
\affiliation{Institut f\"ur Theoretische Physik, Universit\"at Heidelberg, Philosophenweg 16, 69120
Heidelberg, Germany}

\author{Vladimir V. Skokov}
\affiliation{Department of Physics, North Carolina State University, Raleigh, NC 27695, USA}
\affiliation{ExtreMe Matter Institute EMMI, GSI Helmholtzzentrum f\"ur Schwerionenforschung, Planckstrasse 1, 64291 Darmstadt, Germany}

\date{\today}

\begin{abstract}
  Employing the functional renormalization group, we study the isotropic Lifshitz point of the $\mathbb{Z}_2$-symmetric scalar field theory below its upper critical dimension $d=8$ and determine its \emph{lower} critical dimension. We retain all operators of the derivative expansion appropriate for the Lifshitz point up to order $\ord4$, i.e.\ the effective potential and the four field-dependent functions multiplying the two- and four-derivative operators, and we solve the fixed-point equations with their full field dependence. The anomalous dimension is small and negative near $d=8$, as predicted by the two-loop $\varepsilon$-expansion; it changes sign at $d\simeq\DETAZERO$ and grows to $\eta\simeq0.3$ near $d=4$. Optimized by the principle of minimal sensitivity, $\eta$ is nearly independent of the shape of the regulator. For regulator amplitudes that are too large or too small, the Lifshitz fixed point disappears in folds at regulator-dependent dimensions. Between them lies a window of amplitudes in which the fixed point continues below $d=4$, and its field dimension $\Delta_\phi$ decreases smoothly down to the resolution limit of our numerics, which does not allow us to reach $\Delta_\phi=0$ directly. We thus locate the lower critical dimension where $\Delta_\phi$ vanishes by extrapolation. We find $d_l=\DLQ$ along with $\eta=\ETADL$ and $\nu\simeq\NUDL$ at the lower critical dimension. We conjecture that the exact values are rational, i.e.\ $d_l = 7/2$, $\eta = 1/2$, and $\nu=1/3$.
\end{abstract}

\maketitle

\section{Introduction}
\label{sec:intro}

A Lifshitz point is a multicritical point at which a disordered phase, a uniformly ordered phase and a spatially modulated phase meet \cite{Hornreich:1975zz}. At this point the coefficient of the leading gradient term of the order parameter vanishes, and the stiffness against spatial variations is provided by four-derivative terms. When the gradient coefficient vanishes in all $d$ spatial directions, the Lifshitz point is called isotropic, and its Landau--Ginzburg--Wilson action reads
\begin{equation}
  S=\int d^dx\,\Big[\tfrac12(\Box\phi)^2+\tfrac{Z}{2}(\pd\phi)^2+\tfrac{\tau}{2}\phi^2+\tfrac{\lambda}{4!}\phi^4\Big],
  \label{eq:LGW}
\end{equation}
with the Lifshitz point located at $Z=\tau=0$ in mean-field theory. Since the propagator behaves as $1/q^4$, the upper critical dimension is $d_u=8$, and fluctuation corrections can be computed in the $\eps=8-d$ expansion, which is available to two loops \cite{Shpot:2001NPB,Diehl:2002JPA} and, for the anomalous dimension, to three loops \cite{Leite:2005PRB}; see Ref.~\cite{Diehl:2002ActaPhysSlov} for a review. The same propagator, however, also makes fluctuations at low momenta considerably stronger than at an ordinary critical point. The lower critical dimension $d_l$, below which the isotropic Lifshitz point does not survive fluctuations, is therefore expected to be larger than the values $d=1$ ($N=1$) and $d=2$ ($N\ge2$) familiar from ordinary critical points. For the $O(N)$ model with $N\ge2$, the value $d_l=4$ follows from the relation $d_l(m)=2+m/2$ for $m$-axial Lifshitz points \cite{Diehl:2002ActaPhysSlov} and is supported by large-$N$ studies \cite{Zappala:2017vjy} and by FRG indications of a line of Lifshitz points in the $U(1)$ model at $d=4$ \cite{Zappala:2018U1}. For Ising lattices with identical competing interactions along each Cartesian axis, Hornreich \emph{et al.} obtained the lower bound $d_l\geq2$~\cite{Hornreich:1979Ising}. The value of $d_l$ for the rotationally invariant $N=1$ theory remains open.

Whether $d_l$ lies above or below three matters for the interpretation of experiments on polymer blends as well as the structure of the QCD phase diagram. In a mixture of two homopolymers and a diblock copolymer, self-consistent field theory predicts an isotropic Lifshitz point where the disordered, demixed and lamellar phases meet~\cite{Fredrickson:2006book,Broseta:1990JCP}. In the region where these phases were expected to meet, Bates \emph{et al.} observed a bicontinuous microemulsion~\cite{Bates:1997Microemulsions}. Simulations suggest that fluctuations destroy the mean-field Lifshitz point~\cite{Muller:2005AdvPolym} and, in a symmetric blend, can even destabilize the microemulsion channel in favor of three-phase coexistence~\cite{Vorselaars:2020Channel}. The sensitivity of modulated phases to fluctuations is familiar from Brazovskii's analysis, in which fluctuations drive the ordering transition first order~\cite{Brazovskii:1975}. Yet scattering measurements on ternary blends yielded exponents consistent with isotropic Lifshitz scaling~\cite{Schwahn:1999PRL}. If $d_l>3$, such scaling could persist over the range probed by scattering, but it could not describe the asymptotic critical behavior of a three-dimensional blend.
A similar competition between uniform and modulated order arises in quantum chromodynamics (QCD) at high baryon density. In the chiral limit, mean-field models predict a Lifshitz point where a phase with a spatially varying chiral condensate meets the homogeneous phases with broken and restored chiral symmetry~\cite{Nickel2009}. A simple model of finite-density QCD also exhibits spatial pattern formation near its critical point~\cite{Schindler2021}. Drawing on the analogy with polymer blends, Ref.~\cite{Pisarski2019} argued that infrared fluctuations in three dimensions could wash out the point and leave a broad Lifshitz regime. Indeed, even while the matter is homogeneous, its fluctuations can still favor a particular wavelength. Functional calculations in dense QCD find that the static inverse pion propagator has its minimum on a sphere $|\mathbf{q}|=q_*>0$~\cite{Fu2025}. This momentum-space ``moat'' selects a wavelength $2\pi/q_*$ for pion fluctuations. In heavy-ion collisions, such a moat could leave signatures in particle momentum distributions~\cite{Pisarski2021} and two-pion correlations~\cite{Rennecke2023}, and could enhance the production of back-to-back dileptons near threshold~\cite{Nussinov2025}.

Unfortunately, none of the standard tools of critical phenomena gives direct access to $d_l$. The $\eps$ expansion describes the vicinity of $d=8$ only; higher orders are not available, and even if they were, an expansion about $d=8$ would hardly reach $d\simeq4$. Monte Carlo simulations, in turn, are restricted to integer dimensions, so that $d_l$ could only be bracketed by separate studies in $d=3$ and $d=4$; already in $d=3$ such simulations are demanding because of the competing modulated phase and the $q^4$ dispersion~\cite{Mullins:2026}. Moreover, the field dimension of the Lifshitz point, $\Dphi=(d-4+\eta)/2$, lies below the scalar unitarity bound $(d-2)/2$, which precludes the usual positivity bounds of the conformal bootstrap~\cite{Kos:2014bka}. What is needed is a nonperturbative method that works directly in non-integer dimensions, and the functional renormalization group (FRG) \cite{Wetterich:1992yh,Morris:1993qb,Berges:2000ew,Pawlowski:2005xe,Delamotte:2007pf,Dupuis:2020fhh} is such a method. It has been used to follow the critical exponents of the ordinary Ising, Yang--Lee and $O(N)$ models as continuous functions of $d$~\cite{Canet:2002gs,Ballhausen:2003gx,Codello:2014yfa,An:2016lni,Kockler:2026euo,Beretta:2026fna}.

The $N=1$ isotropic Lifshitz point was studied with the FRG by Bonanno and Zappal\`a \cite{Bonanno:2014yia}, who used the proper-time RG and kept the potential together with the field-dependent coefficients of $(\Box\phi)^2$ and $(\pd\phi)^2$. They showed that in the local potential approximation adapted to the Lifshitz point the fixed point exists for $4<d<8$. With the field-dependent coefficients, they found fixed points only for $5.5<d<8$, with $\eta<0$ and $|\eta|\sim0.1$, and their solutions depended on the field range of the integration. Based on these results, they argued that the fixed point ceases to exist where the large-field asymptotics changes character, namely at the dimension where the field dimension $\Dphi=(d-4+\eta)/2$ vanishes. This criterion gives $d_l=4-\eta$, which exceeds $4$ for their negative $\eta$, i.e.\ it implies the surprising ordering $d_l(N=1)>d_l(N\ge2)$---the lower critical dimension \emph{decreases} with $N$. The FRG was also used to address the Lifshitz point at large $N$ in Ref.~\cite{Zappala:2017vjy}, and $m$-axial Lifshitz points in Refs.~\cite{Bervillier:2004PLA,Essafi:2012EPL,Zdybel:2021PRA}.

In this work we revisit the $N=1$ isotropic Lifshitz point and extend the analysis of Ref.~\cite{Bonanno:2014yia}. First, we retain all operators through $\ord{4}$ in the derivative expansion at the Lifshitz point, namely the potential and four field-dependent functions, including the two operators $(\pd\phi)^2\Box\phi$ and $[(\pd\phi)^2]^2$ that were omitted in Ref.~\cite{Bonanno:2014yia}. Second, we use smooth regulators of two different shapes and fix the regulator amplitude by the principle of minimal sensitivity (PMS) \cite{Stevenson:1981vj,Canet:2002gs,Balog:2019rrg}, so that the residual regulator dependence can be quantified. Third, we solve the fixed-point equations with their full field dependence by collocation.

We find that the anomalous dimension $\eta$ is negative only near $d=8$ and \emph{changes sign} at $d\simeq\DETAZERO$; such a sign change is already suggested by the positive $\mathcal{O}(\eps^3)$ term of the $\eps$ expansion \cite{Leite:2005PRB}. At the PMS regulator it is independent of the regulator shape, and since it is positive near $d=4$, $d=4-\eta$ lies \emph{below} four. Away from the PMS regulator, the Lifshitz fixed point (LFP) disappears in a fold at a regulator-dependent dimension, where it annihilates with the multicritical LFP that bifurcates from the Gaussian fixed point at $d=6$; we identify this partner by its exponents near $d=6$, which agree with a one-loop calculation. A second fold bounds the regulator amplitude from below. There is a window of amplitudes between the two folds in which the LFP continues below $d=4$. The PMS maximum of $\eta$ merges with the small-amplitude fold at $d\simeq\DEND$, which limits the optimization of $\eta$ but not the existence of the fixed point. Inside the window, $\Dphi$ decreases smoothly down to the resolution limit of our numerics, $\Dphi\simeq0.1$, and extrapolates to zero at $d_l=\DLQ$.

The paper is organized as follows. In Sec.~\ref{sec:model} we define the exponents and collect exact and perturbative results, including the multicritical LFP near $d=6$. The FRG setup and the derivative expansion at Lifshitz order are introduced in Sec.~\ref{sec:frg}, and the numerical method is described in Sec.~\ref{sec:numerics}. Our results are presented in Sec.~\ref{sec:results}, and we summarize and discuss them in Sec.~\ref{sec:discussion}.
\section{Analytical results}
\label{sec:model}

Before turning to the functional renormalization group, we define the quantities we compute and collect the exact and perturbative results against which we test our calculation. At the isotropic Lifshitz point the propagator scales as $q^{-4+\eta}$, and the scaling dimension of the field is thus
\begin{equation}
  \Dphi=\frac{d-4+\eta}{2}.
  \label{eq:Dphi}
\end{equation}
The LFP has two relevant $\mathbb{Z}_2$-even directions: the temperature-like deformation $\phi^2$, with eigenvalue $\theta_1=1/\nu$, and the gradient term $(\pd\phi)^2$, with eigenvalue $\theta_Z$, which has to be tuned in addition to reach the Lifshitz point. In the odd sector, the magnetic field is the only relevant direction, with $y_h=(d+4-\eta)/2$. For reference, at the Gaussian fixed point one has $\theta_1=4$ and $\theta_Z=2$, while the couplings of $\phi^4$, $\phi^2(\pd\phi)^2$ and $\phi^6$ have the eigenvalues $8-d$, $6-d$ and $2(6-d)$, respectively. The last two become relevant below $d=6$, which, as we discuss below, gives rise to a second, multicritical Lifshitz fixed point.

Near the upper critical dimension the exponents are known to two loops \cite{Shpot:2001NPB,Diehl:2002JPA}, and $\eta$ also to three loops \cite{Leite:2005PRB}. For $N=1$ they read, with $\eps=8-d$,
\begin{equation}
  \eta=-\frac{\eps^2}{180}+\frac{47\,\eps^3}{21600},\quad
  \nu=\frac14+\frac{\eps}{48}+\frac{\eps^2}{2160}.
  \label{eq:eps8}
\end{equation}
Note that, in contrast to an ordinary critical point, the anomalous dimension is negative near $d=8$. The $\mathcal{O}(\eps^3)$ term, however, is positive, and the truncated series changes sign at $\eps=120/47$, i.e.\ at $d\simeq5.45$. The location of this zero is probably not reliable at this order, but it indicates that $\eta$ changes sign at lower $d$.

At $d=6$ the operators $\phi^2(\pd\phi)^2$ and $\phi^6$ become marginal simultaneously. Below six dimensions a multicritical LFP, at which the $\phi^4$ coupling has to be tuned in addition to $\phi^2$ and $(\pd\phi)^2$, therefore bifurcates from the Gaussian fixed point. Safari and Vacca identified a fixed point whose leading interaction is $\phi^2(\pd\phi)^2$ in their perturbative classification near six dimensions~\cite{Safari:2018Box}. To identify this branch in our FRG calculation, we derive its exponents in our normalization. With
\begin{equation}
  S_6=\int d^dx\,\Big[\tfrac12(\Box\phi)^2+\tfrac{h}{4}\phi^2(\pd\phi)^2+\tfrac{g}{6!}\phi^6\Big],
\end{equation}
and $d=6-\eps'$, the one-loop beta functions are (see App.~\ref{app:oneloop})
\begin{align}
  \beta_h&=-\eps' h+\tfrac43Kh^2,\\
  \beta_g&=-2\eps' g+\tfrac{15}{2}Khg-15Kh^3,
\end{align}
with $K=\Omega_6 / (2\pi)^6 = (4\pi)^{-3}$. The fixed point $Kh^*=3\eps'/4$ has the eigenvalues
\begin{equation}
  \theta_h=-\eps',\qquad \theta_g=-\tfrac{29}{8}\eps',\qquad \theta_{\phi^4}=2-\tfrac54\eps',
  \label{eq:oneloop}
\end{equation}
in addition to $\theta_1=4+\mathcal{O}(\eps')$ and $\theta_Z=2+\mathcal{O}(\eps')$. The anomalous dimension first arises at two loops (see App.~\ref{app:oneloop}), from the sunset diagram with two $h$ vertices, and reads
\begin{equation}
  \eta=\frac{9}{512}\eps'^2+\mathcal{O}(\eps'^3),
  \label{eq:eta6}
\end{equation}
which, in contrast to Eq.~\eqref{eq:eps8}, is positive. Since this fixed point has three relevant even directions, one more than the LFP, it is the natural candidate for a partner with which the LFP can annihilate \cite{Kaplan:2009kr}.
\section{Functional renormalization group}
\label{sec:frg}

The FRG flow is governed by the scale-dependent effective action $\Gamma_k$, which interpolates between the classical action at large $k$ and the full effective action at $k\to0$, and obeys the Wetterich equation \cite{Wetterich:1992yh}
\begin{equation}
  \pd_t\Gamma_k=\frac12\,\mathrm{Tr}\Big[\big(\Gamma_k^{(2)}+R_k\big)^{-1}\pd_tR_k\Big],\qquad t=\ln(k/\Lambda).
  \label{eq:wetterich}
\end{equation}
Without a truncation this equation cannot be solved, and the choice of the truncation is the first step of any FRG calculation, which we now describe.

At the Lifshitz point the propagator is dominated by the $q^4$ term, while the coefficient of $q^2$ is a relevant coupling that must be retained as a function of the field. At order $\ord4$, the derivative expansion appropriate for the Lifshitz point therefore contains all independent $\mathbb{Z}_2$-invariant operators with up to four derivatives,
\begin{multline}
  \Gamma_k=\int d^dx\,\Big[U(\phi)+\tfrac12Z(\phi)(\pd\phi)^2+\tfrac12W_1(\phi)(\Box\phi)^2\\
  +\tfrac12W_2(\phi)(\pd\phi)^2\Box\phi+\tfrac12W_3(\phi)\big((\pd\phi)^2\big)^2\Big].
  \label{eq:ansatz}
\end{multline}
Here $W_2$ is an odd function of $\phi$, and all other functions are even. We denote the full truncation in Eq.~\eqref{eq:ansatz} by $\pFour$. It is the analogue, for the Lifshitz point, of the $\ord{4}$ derivative expansion at an ordinary critical point \cite{Canet:2003qd,Balog:2019rrg,DePolsi:2020pjk}, with one important difference: $Z(\phi)$ is not normalized. It may be negative, and its value at the fixed point is part of the solution. To assess the role of the individual operators, we also use the restricted truncation $\pFourW$, which retains $U$, $Z$ and $W_1$ and sets $W_2=W_3=0$; the proper-time flow of Ref.~\cite{Bonanno:2014yia} retains the same restricted set of functions. Finally, in the $\LPAL$ one sets $Z=0$ and $W_1=1$.

For the regulator we use
\begin{equation}
  R_k(q)=W_{0,k}\,k^4\,r(y),\qquad y=q^2/k^2,
  \label{eq:Rk}
\end{equation}
where $W_{0,k}$ is the dimensionless wave-function renormalization of the $q^4$ term and $r$ is a dimensionless shape function. We consider two shapes,
\begin{equation}
  \rW(y)=\alpha\frac{y^2}{e^{y^2}-1},\qquad \rE(y)=\alpha\,e^{-y^2},
  \label{eq:regs}
\end{equation}
which depend on $q$ only through $q^4$ and reduce to the Wetterich and exponential regulators in the variable $q^4/k^4$. The amplitude $\alpha$ is a free parameter, which we vary in order to quantify the regulator dependence. The anomalous dimension is defined by $\eta=-\pd_t\ln W_{0,k}$, and the normalization $w_1(0)=1$ of the dimensionless $W_1$ at the fixed point determines its value.

Why do we use $R_k\propto W_{0,k}$ in Eq.~\eqref{eq:Rk}? At an ordinary critical point the regulator is proportional to the coefficient $Z_k$ of the leading $q^2$ term, which carries the anomalous dimension, while the four-derivative functions are subleading and do not enter $R_k$ (see e.g.~\cite{Kockler:2026euo}). At the Lifshitz point the roles are exchanged: $W_1$ multiplies the leading $q^4$ term and carries $\eta$, while $Z$ is the coupling of the relevant deformation $(\pd\phi)^2$, which is tuned to reach the Lifshitz point. Hence we work with $R_k\propto W_{0,k}$. A regulator proportional to $Z$ would not be a suitable alternative, for two reasons. First, at the LFP the function $Z(\phi)$ changes sign: it is negative at $\phi=0$ and positive at the minimum of the potential, so that the sign of such a regulator would depend on the reference point. Second, $Z$ vanishes at the Gaussian fixed point and, at the LFP, as $d\to8$, where such a regulator would cease to regulate.

To obtain fixed-point equations, we switch to dimensionless variables. With the canonical normalization of Eq.~\eqref{eq:LGW}, $\phi$ has mass dimension $(d-4)/2$, $W_{0,k}$ and $W_1$ are dimensionless, $Z$ has dimension $2$, and $R_k$ and $\Gamma_k^{(2)}$ have dimension $4$. More generally, a function $F$ in Eq.~\eqref{eq:ansatz} that multiplies an operator with $2s$ derivatives and $n$ powers of $\phi$ outside the function has dimension $d-2s-n(d-4)/2$. We therefore introduce
\begin{equation}
  \begin{aligned}
    \phi&=k^{\frac{d-4}{2}}W_{0,k}^{-\frac12}\,\varphi,\\
    f(\varphi)&=k^{-d+2s+n\frac{d-4}{2}}\,W_{0,k}^{-\frac n2}\,F(\phi),
  \end{aligned}
\end{equation}
i.e.\ $u=k^{-d}U$, $z=Z/(W_{0,k}k^2)$, $w_1=W_1/W_{0,k}$, $w_2=k^{(d-4)/2}W_{0,k}^{-3/2}W_2$ and $w_3=k^{d-4}W_{0,k}^{-2}W_3$. At the fixed point $W_{0,k}\propto k^{-\eta}$, and $\varphi$ scales with the dimension $\Dphi$ of Eq.~\eqref{eq:Dphi}. Projecting Eq.~\eqref{eq:wetterich} onto the operators in Eq.~\eqref{eq:ansatz}, we obtain five coupled ordinary differential equations in $\varphi$ as $\partial_t u = \partial_t z = \partial_t w_1 = \ldots = 0$ at a fixed point. Since the operator basis coincides with that of the $\ord{4}$ derivative expansion at an ordinary critical point, we can use the flow equations of Ref.~\cite{Kockler:2026euo}, adapted to $R_k\propto k^4$ as described in App.~\ref{app:numerics}.

Truncated flows depend on the regulator, whereas physical quantities should not~\cite{Litim:2000ci}. Following Refs.~\cite{Canet:2002gs,Balog:2019rrg}, we therefore choose the amplitude $\alpha$ at which the anomalous dimension, $\eta$, is stationary, $\pd\eta/\pd\alpha=0$, i.e.\ least sensitive to this unphysical parameter (the so-called principle of least sensitivity), and we use the spread between the two shapes in Eq.~\eqref{eq:regs} as a measure of the residual regulator dependence.
\section{Numerical method}
\label{sec:numerics}

The fixed-point equations derived in Sec.~\ref{sec:frg} form a system of five coupled nonlinear ordinary differential equations, which we solve numerically. Global fixed-point solutions have also been studied in the derivative expansion for ordinary scalar critical points~\cite{Morris:1994ie,Defenu:2017dec}. In this section we describe how we represent the fixed-point functions, how we compute the stability spectrum and follow the fixed point in $d$, and, finally, what limits the numerics as $\Dphi\to0$.

A common approach in FRG studies is to expand the coefficient functions in powers of the field. In our setup, however, such expansions, either about $\varphi=0$ or about the running minimum of the potential, converge only for $d\gtrsim6.5$. We therefore represent each function on the full real line. With $\xi=\varphi^2/(\varphi^2+\ell^2)$ the expansion for the even functions reads\footnote{For the odd function $W_2$, we multiply the right-hand side by $\varphi/\sqrt{\varphi^2+\ell^2}$.}
\begin{equation}
  f(\varphi)=\Big(1+\frac{\varphi^2}{\ell^2}\Big)^{p_f/2}\sum_{n=0}^{N-1}c_n\,T_n(2\xi-1),
\end{equation}
where $T_n$ are Chebyshev polynomials and $p_f=-c_f/\Dphi$ is the exponent of the large-field asymptotics, $f\sim\varphi^{p_f}$, which is fixed by the scaling term $c_f$ of the flow of $f$. The prefactor thus builds in the correct large-field behavior, while the Chebyshev series resolves the structure at moderate fields. This representation follows the pseudo-spectral approach of Refs.~\cite{Borchardt:2015rxa,Borchardt:2016pif}, here with a single rational map of the field axis and the asymptotic power law in the prefactor. The fixed-point equations are imposed at the Chebyshev nodes, and the resulting system for the coefficients and $\eta$ is solved by Newton's method, with the Jacobian obtained by automatic differentiation. Unless stated otherwise we use $(N,\ell)=(48,3)$, and every fixed point is recomputed on the grids $(56,3)$ and $(64,4)$; for $d\ge5$ the exponents agree to nine significant digits.
The critical exponents follow from the linearized flow around the fixed point.


As we will see in Sec.~\ref{sec:results}, the most interesting region is the approach to $\Dphi=0$; here, however, our numerics reaches its limit due to the large-field tail. The fixed-point potential grows as $u\sim\varphi^{p_u}$ with $p_u=d/\Dphi$, and all other exponents $p_f\propto1/\Dphi$ grow similarly. As a consequence, the Jacobian of the collocation system becomes ill conditioned, with a condition number beyond $10^{17}$ for $\Dphi\simeq0.1$. A large part of this, a factor $10^7$, merely reflects the different scales of the functions and their derivatives and is removed by row and column equilibration. The remaining near-null direction, however, has a physical origin: it is the large-field tail of $u$, and its singular value decreases as $e^{-2/\Dphi}$. This is the discrete counterpart of the continuous family of solutions that appears at $\Dphi=0$ \cite{Bonanno:2014yia}. The loss of resolution is therefore intrinsic to the approach to $d_l$.

To circumwent this problem, we tried two alternatives. First, with the asymptotic power law imposed at the edge of a bounded field domain, the solution depended on the choice of boundary. Second, an expansion about the running point $u''=0$, which reaches $\Dphi=0$ for the Yang--Lee edge singularity \cite{Kockler:2026euo}, does not converge here, just like the expansions about $\varphi=0$ and about the minimum of the average potential.
\section{Results and Discussions}
\label{sec:results}

In this section, we follow the Lifshitz fixed point down from $d=8$ and compare the exponents $\eta$ and $\nu$ in the two truncations. We also vary the regulator amplitude and show how, at large amplitudes, the Lifshitz fixed point collides with a multicritical fixed point. We follow the PMS value of $\eta$ as $d$ decreases until it meets a second fold at small amplitude. The fixed point persists below $d=4$ for a range of amplitudes; this allows us to compare extrapolations of $\Dphi$ along the PMS path and at fixed amplitude. From this comparison we estimate the lower critical dimension.

\begin{figure*}[t]
  \centering
  \includegraphics[width=\textwidth]{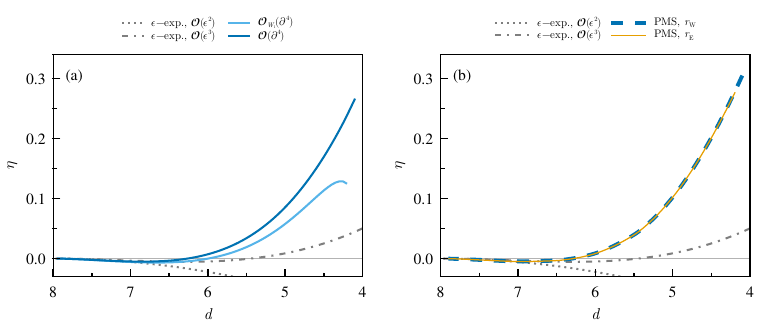}
  \caption{Anomalous dimension of the isotropic Lifshitz point. (a) $\pFourW$ and $\pFour$ truncations at fixed regulator ($\rW$, $\alpha=1$). (b) $\pFour$ at the PMS amplitude for the two regulator shapes, Eq.~\eqref{eq:regs}. The dotted and dash-dotted lines are the $\eps$ expansion of Eq.~\eqref{eq:eps8} to $\mathcal{O}(\eps^2)$ and $\mathcal{O}(\eps^3)$.}
  \label{fig:eta}
\end{figure*}

\subsection{The Lifshitz fixed point below $d=8$}
\label{sec:eta}

\begin{figure}[t]
  \centering
  \includegraphics[width=\columnwidth]{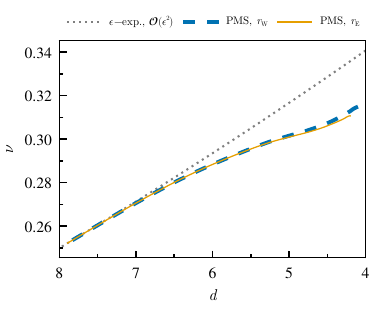}
  \caption{Correlation-length exponent of the isotropic Lifshitz point in the $\pFour$ truncation for the two regulator shapes, evaluated at the PMS amplitude of $\eta$. The dotted line is the two-loop $\eps$ expansion, Eq.~\eqref{eq:eps8}.}
  \label{fig:nu}
\end{figure}

Figure~\ref{fig:eta}(a) shows $\eta(d)$ in the $\pFourW$ and $\pFour$ truncations for $\rW$ at $\alpha=1$. In both truncations $\eta$ is negative near $d=8$, as in the $\eps$ expansion, passes through a shallow minimum near $d\simeq6.7$--$6.9$, changes sign at $d\simeq6.3$ in $\pFour$ and $6.0$ in $\pFourW$ for this regulator, and then grows as $d$ decreases. The two additional operators in $\pFour$, $W_2$ and $W_3$, shift $\eta$ upward, and below $d=5.5$ the anomalous dimension in $\pFour$ is larger than in $\pFourW$ by a factor $1.5$--$2$. These operators are thus quantitatively important at low $d$. The correlation-length exponent, in contrast, is much less sensitive to the truncation: at this regulator, the $\pFourW$ and $\pFour$ values of $\nu$ differ by less than $4\%$.

\subsection{Regulator dependence and fixed-point annihilation}
\label{sec:fold}

\begin{figure*}[t]
  \centering
  \includegraphics[width=\textwidth]{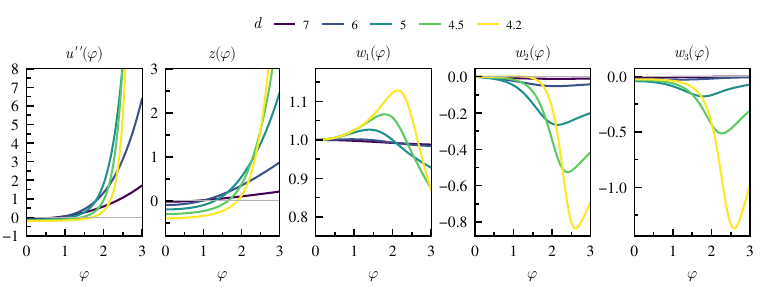}
  \caption{Fixed-point functions of the LFP in the $\pFour$ truncation at the PMS amplitude ($\rW$) for $d=7$, $6$, $5$, $4.5$ and $4.2$, as functions of the dimensionless field $\varphi$; $w_1(0)=1$ by normalization.}
  \label{fig:functions}
\end{figure*}

\begin{figure}[t]
  \centering
  \includegraphics[width=\columnwidth]{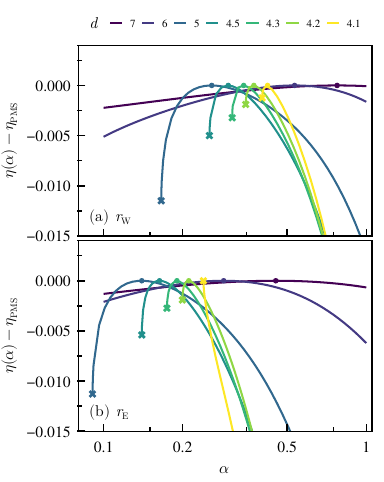}
  \caption{Dependence of $\eta$ on the regulator amplitude at fixed $d$, relative to its maximum $\eta_{\mathrm{PMS}}$ (dots), for (a) $\rW$ and (b) $\rE$. Crosses mark the small-amplitude fold, below which the LFP does not exist.}
  \label{fig:pms}
\end{figure}

Varying the regulator amplitude changes the dimension at which the LFP disappears. For large amplitudes the LFP disappears at a dimension $d^*$ well above four. As $d^*$ is approached from above, an irrelevant eigenvalue rises to zero (for $d^*\gtrsim5.3$ it is a complex pair that becomes real at the fold), and natural continuation stalls. Pseudo-arclength continuation then passes a turning point at which the eigenvalue vanishes as $\theta\propto(d-d^*)^{1/2}$, the characteristic behavior of a fold. Beyond the turning point, the branch continues upward in $d$ as a second fixed point with three relevant directions. To identify this partner, we follow it towards $d=6$. At $d\to6$ we find $\eta\to0$, $\theta_1\to4$ and $\theta_Z\to2$, while its third relevant eigenvalue and the two least irrelevant ones approach the one-loop values of Eq.~\eqref{eq:oneloop}: averaged over eight regulators, $\theta_{\phi^4}=2-1.25\,\eps'$, $\theta_h=-\,\eps'$ and $\theta_g=\THGFRG\,\eps'$. The partner is therefore the multicritical LFP of Sec.~\ref{sec:model}, and the LFP ends by annihilation with it. The anomalous dimension on the partner branch is positive near $d=6$, in agreement with Eq.~\eqref{eq:eta6}, although the derivative expansion somewhat underestimates its $\mathcal{O}(\eps'^2)$ coefficient: we get $\eta/\eps'^2\simeq10^{-2}$ versus perturbative $9/512\simeq1.8\cdot10^{-2}$.

\begin{figure*}[t]
  \centering
  \includegraphics[width=\textwidth]{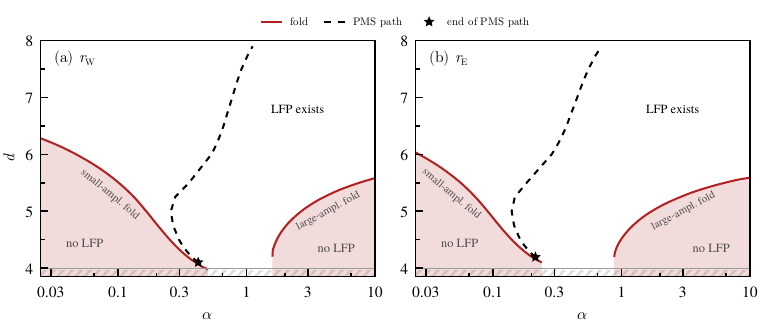}
  \caption{Region of existence of the LFP in the $\pFour$ truncation in the plane of regulator amplitude $\alpha$ and dimension $d$ for (a) $\rW$ and (b) $\rE$. The LFP exists above the fold lines; shaded: no LFP. Left: small-amplitude folds; right: annihilation with the multicritical LFP. Dashed: PMS path, ending (star) where the maximum of $\eta(\alpha)$ merges with the small-amplitude fold. Hatched: below $d\simeq3.95$ the fixed-$\alpha$ continuations reach the resolution limit $\Dphi\simeq0.1$ of our numerical method. }
  \label{fig:region}
\end{figure*}

The location of the fold, however, depends strongly on the regulator as demonstrated by the right boundaries of the existence region in Fig.~\ref{fig:region}.

\subsection{Minimal sensitivity}
\label{sec:pms}

We now apply the PMS criterion of Sec.~\ref{sec:frg}. At fixed $d$, $\eta(\alpha)$ has a single maximum, see Fig.~\ref{fig:pms}, which we take as the PMS value. The values of $\eta$ at the maximum are listed in Table~\ref{tab:pms}. The two regulator shapes agree to better than one percent for $d\le5.5$; above, where $\eta$ itself is small, they differ by at most $4\times10^{-4}$. $\eta_{\mathrm{PMS}}$ changes sign at $d=6.301$ ($\rW$) and $6.285$ ($\rE$), i.e.\ at a combined $d\simeq\DETAZERO(1)$. For the correlation-length exponent we do not perform a separate optimization; instead, we evaluate $\nu$ at the PMS amplitude of $\eta$. The result is shown in Fig.~\ref{fig:nu} and listed in Table~\ref{tab:pms}.

Figure~\ref{fig:functions} shows the fixed-point functions at the PMS amplitude. As $d$ decreases, $z(\varphi)$ becomes increasingly negative near $\varphi=0$ and positive at large field, and $w_2$ and $w_3$ develop pronounced minima at $\varphi\simeq2$--$2.6$, which grow rapidly below $d=5$. The latter reflects the growing importance of the operators $(\pd\phi)^2\Box\phi$ and $[(\pd\phi)^2]^2$ at low $d$, which we already observed in $\eta$.

\begin{table*}[t]
  \caption{Anomalous dimension and correlation-length exponent of the LFP in the $\pFour$ truncation for the two regulator shapes; $\nu_{\mathrm{PMS}}$ is evaluated at the PMS amplitude of $\eta$. Below $d\simeq4.15$ the maximum is absent for $\rE$; see Sec.~\ref{sec:end}. For reference, at $d=8$, $\eta=0$ and $\nu=1/4$.}
  \label{tab:pms}
  \begin{ruledtabular}
    \begin{tabular}{lcccc}
      $d$ & $\eta_{\mathrm{PMS}}(\rW)$ & $\nu_{\mathrm{PMS}}(\rW)$ & $\eta_{\mathrm{PMS}}(\rE)$ & $\nu_{\mathrm{PMS}}(\rE)$\\
      \hline
      7.5 & $-0.00215$ & 0.2604 & $-0.00220$ & 0.2604\\
      7.0 & $-0.00478$ & 0.2706 & $-0.00493$ & 0.2706\\
      6.5 & $-0.00311$ & 0.2801 & $-0.00338$ & 0.2801\\
      6.0 & $\phantom{-}0.00878$ & 0.2884 & $\phantom{-}0.00841$ & 0.2884\\
      5.5 & 0.0397 & 0.2956 & 0.0395 & 0.2955\\
      5.0 & 0.1021 & 0.3016 & 0.1022 & 0.3010\\
      4.5 & 0.2015 & 0.3073 & 0.2011 & 0.3061\\
      4.2 & 0.2774 & 0.3129 & 0.2754 & 0.3107\\
      4.1 & 0.3051 & 0.3149 & \multicolumn{2}{c}{no maximum}\\
      \hline
      4.0\footnotemark[1] & 0.334 & 0.317 & 0.331 & 0.314\\
      3.5\footnotemark[1] & 0.500 & 0.333 & 0.489 & 0.325\\
    \end{tabular}
  \end{ruledtabular}
  \footnotetext[1]{Extrapolated: quadratic fits of $\Dphi$ and $\nu_{\mathrm{PMS}}$ along the PMS path with $d\le4.75$ (Sec.~\ref{sec:dphi}); no PMS amplitude exists at $d\le4$.}
\end{table*}

\begin{figure*}[t]
  \centering
  \includegraphics[width=\textwidth]{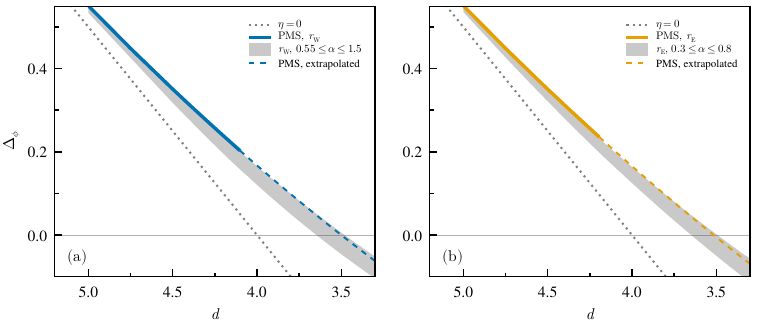}
  \caption{Field dimension $\Dphi=(d-4+\eta)/2$ along the PMS path (colored) for (a) $\rW$ and (b) $\rE$. The gray band shows the range of $\Dphi$ at fixed regulator amplitude across the window, $0.55\le\alpha\le1.5$ ($\rW$) and $0.3\le\alpha\le0.8$ ($\rE$); curves are extrapolated to $\Dphi=0$. Dashed: the same extrapolation of the PMS path. The dotted line is $\eta=0$ ($\LPAL$).}
  \label{fig:dphi_rays}
\end{figure*}

\subsection{Small-amplitude fold and the end of the PMS path}
\label{sec:end}

The scans in $\alpha$ reveal that the LFP disappears not only at large but also at small amplitudes, in a second fold. At fixed $d$, the downward scan in $\alpha$ ends at $\alpha_{\mathrm{f}}(d)$, where a real irrelevant eigenvalue vanishes (crosses in Fig.~\ref{fig:pms}); equivalently, at fixed small $\alpha$ the branch turns at a fold in $d$. The resulting region in the $(\alpha,d)$ plane in which the LFP exists is shown in Fig.~\ref{fig:region}, together with the large-$\alpha$ folds and the PMS path. The small-$\alpha$ boundary rises steeply as $d$ decreases. In contrast to the large-amplitude fold, the partner of the LFP at this fold is not the multicritical LFP. Following the branch through the small-amplitude fold, we find that $\theta_1$ and $\theta_Z$ merge into a complex pair, a third relevant eigenvalue appears, and $\eta$ decreases and becomes negative. Moreover, this partner does not reach $d=6$ but terminates at lower $d$. The small-amplitude fold is therefore not connected to a perturbatively accessible fixed point.

Between the two families of folds lies a window of amplitudes in which the LFP exists. As Fig.~\ref{fig:region} shows, this window narrows as $d$ decreases, mainly from below. Nevertheless, it remains open down to the lowest dimensions we can resolve.

The PMS path runs inside this window, but as $d$ decreases the maximum of $\eta(\alpha)$ approaches the lower boundary, see Fig.~\ref{fig:region}. Eventually the two merge, and below
\begin{equation}
  d\simeq\DEND,\qquad \eta\simeq\ETAEND,\qquad \Dphi\simeq\DPHIEND,
  \label{eq:dend}
\end{equation}
$\eta$ increases monotonically as $\alpha$ decreases all the way to the fold, so that the maximum no longer exists. We emphasize that below this dimension the LFP still exists for larger $\alpha$; it is only $\eta$ that no longer has a stationary point in $\alpha$.

\begin{figure}[t]
  \centering
  \includegraphics[width=\columnwidth]{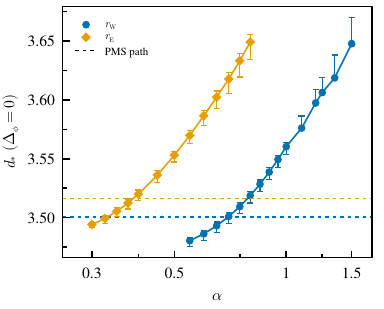}
  \caption{Dimension $d_*$ at which the extrapolated field dimension vanishes, at fixed regulator amplitude in the window, for $\rW$ and $\rE$. Bars: fits with $d\le4.5$ to $d\le5$. Dashed: the values along the PMS path.}
  \label{fig:dstar_alpha}
\end{figure}

\subsection{Field dimension and the lower critical dimension}
\label{sec:dphi}



As discussed in Sec.~\ref{sec:numerics}, the large-field behavior of the fixed-point functions, $u\sim\phi^{d/\Dphi}$, is controlled by the field dimension. When $\Dphi$ vanishes, the discrete set of scaling solutions turns into a continuous family, and, following Ref.~\cite{Bonanno:2014yia}, we identify the lower critical dimension with $\Dphi=0$. This criterion is supported by the $\LPAL$, where it is exact: in this approximation the flow of the potential maps onto that of a scalar theory in $d/2$ dimensions with a $q^2$ regulator \cite{Bonanno:2025LR}, and the LFP ends at $d=4$, precisely where $\Dphi=0$ \cite{Bonanno:2014yia}. Along the PMS path, shown by the colored lines in Fig.~\ref{fig:dphi_rays}, $\Dphi$ decreases almost linearly, with a slope of $\simeq0.36$. A quadratic fit to the PMS points vanishes at $d\simeq\DSTARPMSW$ for $\rW$ and at $d\simeq\DSTARPMSE$ for $\rE$.

Since the LFP itself continues inside the window of amplitudes, we can test it with fixed-point solutions that reach closer to $\Dphi=0$. To this end, Fig.~\ref{fig:dphi_rays} also shows $\Dphi(d)$ at fixed $\alpha$ across the window, for $0.55\le\alpha\le1.5$ ($\rW$) and $0.3\le\alpha\le0.8$ ($\rE$). Their extrapolations vanish at
\begin{equation}
  d_*(\alpha)=\DSTARFIXW\ (\rW),\qquad d_*(\alpha)=\DSTARFIXE\ (\rE),
  \label{eq:dstar_alpha}
\end{equation}
where $d_*$ increases monotonically with $\alpha$, as shown in Fig.~\ref{fig:dstar_alpha}. We checked that varying the fit range between $d\le4.5$ and $d\le5$ does not affect $d_*$. Note that $d_*(\alpha)$ has no stationary point inside the window, so that the PMS criterion cannot be applied to $d_l$ directly. For both shapes, the PMS crossing lies near the lower end of the band. We therefore take the mean of the two PMS values as our estimate and the spread over the window, for both regulator shapes, as its uncertainty,
\begin{equation}
  d_l=\DLQ .
  \label{eq:dl}
\end{equation}
Since $\Dphi=0$ at this point, the anomalous dimension at $d_l$ follows directly as $\eta=4-d_*$. The correlation-length exponent, in contrast, is not fixed by the condition $\Dphi=0$. Extrapolating $\nu_{\mathrm{PMS}}(d)$ in the same way to the PMS crossings gives $\nu=0.333$ for $\rW$ and $0.325$ for $\rE$, and varying the fit range between $d\le4.5$ and $d\le5$ changes these values by $\le3\cdot 10^{-3}$. At the lower critical dimension, we thus find
\begin{equation}
  \eta(d_l)=\ETADL,\qquad \nu(d_l)\simeq\NUDL.
  \label{eq:exp_dl}
\end{equation}
If $\nu$ remains finite as our extrapolation suggests, the order-parameter exponent $\beta=\nu\Dphi$ vanishes at $d_l$, where $\Dphi=0$. This raises the possibility of an order-parameter jump accompanied by a diverging correlation length. Transitions that are discontinuous in the order parameter and yet show critical scaling are known in other contexts, e.g.\ the Gross--Witten--Wadia transition in a matrix model of deconfinement \cite{Pisarski:2012bj}.

Our results in Eqs.~\eqref{eq:dl} and \eqref{eq:exp_dl} rely on two assumptions. First, that the order of the derivative expansion we employ is sufficient to describe dynamics near the lower critical dimension. Our extrapolation to $\Dphi=0$ covers $\approx0.4$ units in $d$ below the last converged points, in a region with $\eta\simeq0.3$--$0.5$, where our derivative expansion might show poor convergence. Second, our procedure assumes that the small-amplitude fold does not close the window before $\Dphi$ vanishes. Although we find no indication of such a closure in the range we can resolve, we cannot explicitly show that the window remains open all the way to $\Dphi=0$.
\begin{figure}[t]
  \centering
  \includegraphics[width=\columnwidth]{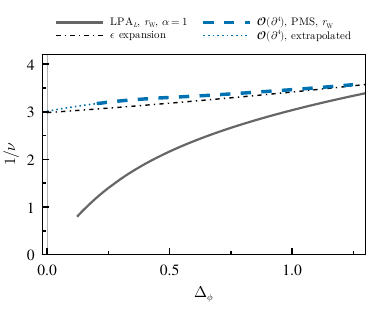}
  \caption{Inverse correlation-length exponent against the field dimension on the approach to the lower critical dimension. Gray: $\LPAL$ ($\rW$, $\alpha=1$), where $1/\nu\to0$ together with $\Dphi$. Blue: $\ord4$ along the PMS path ($\rW$); dotted: quadratic extrapolation to $\Dphi=0$. Dash-dotted: $\eps$ expansion, Eq.~\eqref{eq:eps8}, with $\eta$ to $\mathcal{O}(\eps^3)$ in $\Dphi$ and $1/\nu$ to $\mathcal{O}(\eps^2)$.}
  \label{fig:nu_dphi}
\end{figure}

\section{Conclusions}
\label{sec:discussion}

In this work we have studied the $N=1$ isotropic Lifshitz point from $d=8$ down to approximately its lower critical dimension with the FRG at order $\ord4$ of the derivative expansion appropriate for the Lifshitz point, retaining the potential and all four field-dependent gradient functions.

We extracted the anomalous dimension as a function of the number of dimensions. It is negative only near $d=8$, changes sign at $d\simeq\DETAZERO$, in qualitative agreement with the three-loop $\eps$ expansion \cite{Leite:2005PRB}, and is positive and growing below (cf.\ Ref.~\cite{Bonanno:2014yia}), reaching $\eta\simeq0.3$ near $d=4$. At the PMS amplitude it is virtually independent of the regulator shape.

We also analyzed the fate of the fixed point. For regulator amplitudes away from the optimum, the LFP ends in a fold by annihilation with the multicritical LFP that bifurcates from the Gaussian fixed point at $d=6$. A second fold bounds the amplitude from below, and between the two folds the LFP continues below $d=4$. The PMS maximum of $\eta$ merges with the small-amplitude fold at $d\simeq\DEND$; this ends the optimization of $\eta$, but not the fixed point. Inside the window, the field dimension decreases smoothly down to the resolution limit of our numerics, $\Dphi\simeq0.1$, where the continuations stop due to numerical instability. As we have argued, this is to be expected: the large-field tail $u\sim\varphi^{d/\Dphi}$ can no longer be resolved in the $\Dphi\to0$ limit, and the approach to the continuous family of solutions at $\Dphi=0$ appears as a near-singular mode breaking our numerics.

Identifying $d_l$ with $\Dphi=0$ we get $d_l=\DLQ$ at $\ord4$ in the derivative expansion, where the spread covers the amplitudes in the window and the two regulator shapes. Curiously, our central values are very close to simple rational numbers,
\begin{equation}
  d_l=\frac{7}{2}, \quad  \eta(d_l)=\frac{1}{2},  \quad \nu(d_l)=\frac{1}{3},
\end{equation}
and we conjecture that these values are exact. We know of no argument that singles them out, and the numerical agreement may be coincidental at this order of the derivative expansion.

The value of $\nu$ at $d_l$ deserves a comment. At the lower critical dimension of the models where it is known, the critical temperature goes to zero and the thermal eigenvalue vanishes: $1/\nu\simeq d-2$ for the $O(N\ge3)$ model near two dimensions \cite{Brezin:1976PRL}, $1/\nu\simeq d-1$ for the Ising model near one dimension \cite{Wallace:1979PRL}, and $1/\nu$ vanishes linearly in $d-4$ at the Lifshitz point with $N\ge2$ \cite{Grest:1978PRB}. In all these cases $\Dphi$ and $1/\nu$ vanish together. The $\LPAL$ follows this pattern: as $\Dphi\to0$, $1/\nu$ drops steeply, see Fig.~\ref{fig:nu_dphi}. At $\ord4$, in contrast, $1/\nu$ is almost flat; it decreases from $3.4$ at $\Dphi\simeq0.8$ to $3.2$ at the smallest $\Dphi$ we resolve and extrapolates to $\simeq3$ at $\Dphi=0$. At this order, the two signatures of the lower critical dimension therefore do not coincide. We see two possible explanations. The first is a limitation of the truncation: the derivative expansion at $\ord4$ may capture the vanishing of the field dimension, but not the mechanism that drives the critical temperature to zero, which involves large, nonuniform field configurations that are poorly represented by a gradient expansion. In this case $1/\nu$ should turn down close to $d_l$, in a region not resolved at this order. The second is that the $N=1$ Lifshitz point is a genuine exception to this pattern: the order parameter would then vanish discontinuously at $d_l$, $\beta=\nu\Dphi=0$, while the correlation length still diverges with a finite $\nu$, as discussed below Eq.~\eqref{eq:exp_dl}. This possibility is not unnatural: unlike for $N\ge2$, where Goldstone modes with a $q^4$ dispersion destroy the ordered phase at the Lifshitz point for $d\le4$ \cite{Grest:1978PRB}, for $N=1$ there are no Goldstone modes, and the uniform ordered phase is stable down to $d=1$. The disappearance of the Lifshitz point is then tied to the modulated phase, which in the isotropic case lacks orientational long-range order \cite{Diehl:2002ActaPhysSlov}, rather than to a vanishing critical temperature. Distinguishing between the two scenarios requires going beyond $\ord4$ in the derivative expansion. A further possibility, which we consider unlikely, is that the annihilation with the multicritical LFP at the large-amplitude fold, see Sec.~\ref{sec:fold}, is a physical effect, so that the LFP terminates at a finite $\Dphi$ before the lower critical dimension is reached. In our truncation, however, the location of this fold is not universal: for $\rE$ it moves from $d^*\simeq4.5$ at $\alpha=1$ to $\simeq5$ at $\alpha=2$ and $\simeq5.4$ at $\alpha=4$, and at equal amplitude it differs between the two regulator shapes, $d^*\simeq4.7$ for $\rW$ at $\alpha=2$. A physical annihilation would occur at a regulator-independent dimension. Moreover, such an annihilation has no counterpart in related models: at the Lifshitz point with $N\ge2$ the LFP persists down to $d_l=4$ \cite{Grest:1978PRB}, and the Ising fixed point reaches its lower critical dimension $d_l=1$ with $\Dphi\to0$ \cite{Wallace:1979PRL} rather than by colliding with the tricritical fixed point.

It is certain, however, that $\eta$ is positive near $d=4$, and thus $d_l$ lies \emph{below} the value $d_l>4$ suggested in Ref.~\cite{Bonanno:2014yia}, and also below $d_l=4$ for $N\ge2$ \cite{Diehl:2002ActaPhysSlov,Zappala:2017vjy,Zappala:2018U1}. At the same time, it lies above $d=3$, which is consistent with the destruction of the isotropic Lifshitz point in three-dimensional polymer blends observed in simulations \cite{Muller:2005AdvPolym}.

A few questions can be addressed in the future. First, our result for $d_l$ rests on an extrapolation of $\Dphi$ over $\approx0.4$ units in $d$ in a region where $\eta$ is large, and on the assumption that the window of amplitudes stays open down to $\Dphi=0$. Both aspects could be tested by the next order of the derivative expansion with full field dependence and/or by a vertex expansion that resolves the momentum dependence of the propagator around its minimum.
Second, Monte Carlo simulations of the isotropic Lifshitz point in four dimensions would further support our findings, by establishing whether a continuous transition with Lifshitz scaling exists there. Such simulations are, however, numerically demanding: the competing modulated phase and the $q^4$ dispersion require large four-dimensional lattices and a careful tuning of two relevant couplings in addition to the temperature.

\begin{acknowledgments}
  We thank J. Pawlowski, R. Pisarski, F. Rennecke, and T. Sch\"afer for discussions. V.S. is indebted to ITP Heidelberg for hospitality and for creating a stimulating environment that led to this work. K.K. acknowledges funding by the GSI Helmholtzzentrum f\"ur Schwerionenforschung and by HGS-HIRe for FAIR. This research was supported in part by the ExtreMe Matter Institute EMMI at the GSI Helmholtzzentrum f\"ur Schwerionenforschung, Darmstadt, Germany. This work is funded by the Deutsche Forschungsgemeinschaft (DFG, German Research Foundation) under Germany's Excellence Strategy EXC 2181/1 -- 390900948 (the Heidelberg STRUCTURES Excellence Cluster) and the Collaborative Research Centre SFB 1225 -- 273811115 (ISOQUANT).
\end{acknowledgments}

\appendix
\section{Multicritical Lifshitz point at one and two loops}
\label{app:oneloop}

In this appendix we derive the perturbative results for the multicritical LFP quoted in Sec.~\ref{sec:model}, which we use to identify the partner of the LFP at the large-amplitude fold.

We consider the action
\begin{equation}
  S=\int d^dx\,\Big[\tfrac12(\Box\phi)^2+\tfrac{h}{4}\phi^2(\pd\phi)^2+\tfrac{\lambda}{4!}\phi^4+\tfrac{g}{6!}\phi^6\Big]
  \label{eq:S6app}
\end{equation}
in $d=6-\eps'$ dimensions. Compared with $S_6$ of Sec.~\ref{sec:model}, we have added the $\phi^4$ coupling $\lambda$, which is relevant and has to be tuned at the multicritical point, since we need its eigenvalue. The other two relevant couplings, $\tau\phi^2$ and $Z(\pd\phi)^2$, are tuned to their critical values. We work with massless propagators and discard power divergences by utilizing dimensional regularization. The canonical dimensions of the couplings follow from $[\phi]=(d-4)/2$:
\begin{equation}
  \begin{aligned}
    {[h]}&=6-d=\eps',\qquad [g]=12-2d=2\eps',\\
    [\lambda]&=8-d=2+\eps'.
  \end{aligned}
\end{equation}
Thus $h$ and $g$ are marginal at $d=6$, while $\lambda$ is strongly relevant.

The propagator is
\begin{equation}
  G(q)=\frac{1}{q^4},
\end{equation}
and we use the shorthand $\int_q\equiv\int d^dq/(2\pi)^d$. The vertices for $\phi^4$ and $\phi^6$ are simply $\lambda$ and $g$. For the derivative coupling, with all momenta $p_1,\dots,p_4$ incoming, each of the six pairs of legs can carry the two gradients, and we obtain
\begin{equation}
  V_4(p_1,p_2,p_3,p_4)=-h\sum_{a<b}p_a\cdot p_b=\frac h2\sum_{a=1}^4p_a^2,
  \label{eq:V4}
\end{equation}
where we used momentum conservation, $\big(\sum_ap_a\big)^2=0$.

In $d=6$, all divergences we need are logarithmic. With an ultraviolet cutoff $\Lambda$ and an infrared scale $\mu$ they take the form
\begin{equation}
  \int_q\frac{1}{q^6}=\frac{\Omega_6}{(2\pi)^6}\int_\mu^\Lambda\frac{dq}{q}=K\ln\frac\Lambda\mu,\qquad K=\frac{1}{(4\pi)^3},
  \label{eq:Klog}
\end{equation}
where $\Omega_6=\pi^3$ is the area of the unit sphere in six dimensions. The renormalized couplings at the scale $\mu$ are obtained by absorbing these logarithms, and the beta functions follow for the dimensionless couplings $\hat h=\mu^{-\eps'}h$, $\hat g=\mu^{-2\eps'}g$ and $\hat\lambda=\mu^{-2-\eps'}\lambda$. To simplify the notation, we drop the hats below.

We now compute the beta functions. We begin with the couplings $\lambda$ and $g$, which multiply operators without derivatives. These are most easily obtained from the one-loop effective potential in a constant background field $\phi$. The second functional derivative of the action is then
\begin{equation}
  S^{(2)}(q)=q^4+a\,q^2+b,
\end{equation}
with
\begin{equation}
  a=\frac h2\phi^2,\qquad b=\frac\lambda2\phi^2+\frac{g}{24}\phi^4,
\end{equation}
where the term $aq^2$ arises from $(h/4)\phi^2(\pd\delta\phi)^2$; the terms with $\pd\phi$ vanish for a constant background. The one-loop effective potential is
\begin{equation}
  U_{\mathrm{1loop}}=\frac12\int_q\ln\big(q^4+aq^2+b\big).
\end{equation}
Expanding the logarithm in powers of $a$ and $b$, the terms that fall off as $q^{-6}$, and are thus logarithmically divergent according to Eq.~\eqref{eq:Klog}, are
\begin{equation}
  \begin{aligned}
    &\frac12\int_q\Big[-\frac{ab}{q^6}+\frac{a^3}{3q^{6}}\Big]\\
    &\quad=\Big[-\frac{h\lambda}{8}\phi^4+\Big(\frac{h^3}{48}-\frac{hg}{96}\Big)\phi^6\Big]K\ln\frac\Lambda\mu.
  \end{aligned}
\end{equation}
Comparing with the tree-level terms $\lambda\phi^4/4!$ and $g\phi^6/6!$ in Eq.~\eqref{eq:S6app}, we read off the renormalized couplings at the scale $\mu$,
\begin{align}
  \lambda(\mu)&=\lambda-3Kh\lambda\ln\frac\Lambda\mu,\\
  g(\mu)&=g+\Big(15Kh^3-\frac{15}{2}Khg\Big)\ln\frac\Lambda\mu.
\end{align}
Note that the contribution $g^2$ to $g(\mu)$ first arises at two loops, since a one-loop diagram with two $\phi^6$ vertices has eight external legs.

The renormalization of $h$ requires the momentum dependence of the four-point function. At one loop, $\Gamma^{(4)}$ receives contributions from the three channels $s$, $t$ and $u$. In the $s$ channel, the external legs $p_a$ and $p_b$ attach to one vertex and $p_c$, $p_d$ to the other, the loop momenta are $q$ and $P-q$ with $P=p_a+p_b$, and $s=P^2$. Using Eq.~\eqref{eq:V4} for both vertices,
\begin{equation}
  \Gamma^{(4)}_s=-\frac12\int_q\frac{V_4^{(ab)}\,V_4^{(cd)}}{q^4\,(P-q)^4},
\end{equation}
with $V_4^{(ab)}=V_4(p_a,p_b,-q,q-P)$ and $V_4^{(cd)}=V_4(p_c,p_d,q,P-q)$.
To extract the logarithm, we expand the integrand for large $q$ to second order in the external momenta and average over the directions of $q$, using $\langle(P\cdot q)^2\rangle=P^2q^2/6$ in six dimensions. The coefficient of $q^{-6}$ is then
\begin{equation}
  \Gamma^{(4)}_s=-\frac{h^2}{12}\Big[3\big(p_a^2+p_b^2+p_c^2+p_d^2\big)-s\Big]K\ln\frac\Lambda\mu.
\end{equation}
The terms of higher order in $q$ are power divergences; we discard them. Summing over all three channels and using $s+t+u=\sum_ap_a^2$, we obtain
\begin{equation}
  \Gamma^{(4)}=\frac12\sum_ap_a^2\,\Big[h-\frac43Kh^2\ln\frac\Lambda\mu\Big],
\end{equation}
i.e.\ $h(\mu)=h-\tfrac43Kh^2\ln(\Lambda/\mu)$.

Finally, we check the two-point function. At one loop it is given by the tadpole with one $V_4$ vertex, $\tfrac12\int_qV_4(p,-p,q,-q)\,G(q)=\tfrac h2\int_q(p^2+q^2)/q^4$. This contribution is at most of order $p^2$ and is a pure power divergence, which renormalizes the tuned coupling $Z$. There is therefore no $p^4\ln p$ term at one loop, the field is not renormalized, and $\eta=\mathcal{O}(\eps'^2)$.

Taking the derivative with respect to $\ln\mu$ and including the canonical dimensions, we arrive at the one-loop beta functions
\begin{align}
  \beta_h&=-\eps'h+\frac43Kh^2,\label{eq:betah_app}\\
  \beta_g&=-2\eps'g+\frac{15}{2}Khg-15Kh^3,\\
  \beta_\lambda&=-(2+\eps')\lambda+3Kh\lambda.
\end{align}

Besides the Gaussian fixed point, Eq.~\eqref{eq:betah_app} has the zero
\begin{equation}
  Kh^*=\frac34\eps',
\end{equation}
and correspondingly $g^*=\mathcal{O}(\eps'^2)$ and $\lambda^*=0$. Since $\beta_h$ does not depend on $g$ and $\lambda$, and $\beta_\lambda$ is proportional to $\lambda$, the stability matrix $\pd\beta_i/\pd c_j$, with $c=(h,g,\lambda)$, is triangular at this order, and the eigenvalues $\theta_i=-\pd\beta_i/\pd c_i$ can be read off from the diagonal:
\begin{align}
  \theta_h&=\eps'-\frac83Kh^*=-\eps',\\
  \theta_g&=2\eps'-\frac{15}{2}Kh^*=-\frac{29}{8}\eps',\\
  \theta_{\phi^4}&=2+\eps'-3Kh^*=2-\frac54\eps'.
\end{align}
These are the values quoted in the main text. Thus $h$ and $g$ are irrelevant at the multicritical LFP, while $\lambda$ remains relevant and constitutes its third relevant even direction.

Since the field is not renormalized at one loop, the leading contribution to $\eta$ arises at two loops. The only two-loop self-energy diagram that produces a $p^4\ln p$ term is the sunset diagram with two $V_4$ vertices. Diagrams with a $\phi^6$ vertex are of higher order in $\eps'$, since $g^*=\mathcal{O}(\eps'^2)$. With $q_3=p-q_1-q_2$, the sunset contributes
\begin{equation}
  \Gamma^{(2)}(p)\supset-\frac16\int_{q_1}\int_{q_2}V_4^2\,G(q_1)G(q_2)G(q_3),
\end{equation}
where, by Eq.~\eqref{eq:V4},
\begin{equation}
  V_4=V_4(p,-q_1,-q_2,-q_3)=\frac h2\big(p^2+q_1^2+q_2^2+q_3^2\big).
\end{equation}
Expanding $V_4^2$, the numerator factors $q_i^2$ cancel powers of the propagators. It is therefore convenient to introduce the massless two-loop sunset integral,
\begin{equation}
  I(a,b,c)=\int_{q_1}\int_{q_2}\frac{1}{(q_1^2)^a\,(q_2^2)^b\,(q_3^2)^c}.
  \label{eq:Iabc}
\end{equation}
Performing the two one-loop integrations, we obtain
\begin{align}
  I(a,b,c)&=\frac{(p^2)^{d-a-b-c}}{(4\pi)^d}\,F(a,b,c),\label{eq:Iabc2}\\
  F(a,b,c)&=\mathcal{G}(b,c)\,\mathcal{G}\big(a,b+c-\tfrac d2\big),
\end{align}
with the dimensionless coefficient of the one-loop integral,
\begin{equation}
  \mathcal{G}(a,b)=\frac{\Gamma(\frac d2-a)\,\Gamma(\frac d2-b)\,\Gamma(a+b-\frac d2)}{\Gamma(a)\,\Gamma(b)\,\Gamma(d-a-b)}.
\end{equation}

In terms of Eq.~\eqref{eq:Iabc}, the square of the vertex gives
\begin{equation}
  \begin{aligned}
    &\int_{q_1}\int_{q_2}\frac{(p^2+q_1^2+q_2^2+q_3^2)^2}{q_1^4q_2^4q_3^4}\\
    &\qquad=p^4I(2,2,2)+6p^2I(1,2,2)+6I(1,1,2).
  \end{aligned}
\end{equation}
Here the term $2p^2(q_1^2+q_2^2+q_3^2)$ gives three equal contributions $2p^2I(1,2,2)$, and the cross terms $2q_i^2q_j^2$ with $i<j$ give three equal contributions $2I(1,1,2)$. The remaining terms $q_i^4$ cancel a propagator completely and lead to scaleless integrals, which vanish in dimensional regularization. The sunset contribution can therefore be written as
\begin{align}
  \Gamma^{(2)}(p)&=p^4\Big[1-\frac{h^2}{24}\,\frac{(p^2)^{-\eps'}}{(4\pi)^d}\,\Sigma(\eps')\Big],\\
  \Sigma(\eps')&=F(2,2,2)+6F(1,2,2)+6F(1,1,2).
\end{align}

In $d=6-\eps'$ each coefficient has a simple pole,
\begin{equation}
  \begin{aligned}
    F(2,2,2)&=\frac{1}{2\eps'},\qquad F(1,2,2)=-\frac{1}{6\eps'},\\
    F(1,1,2)&=\frac{1}{48\eps'},
  \end{aligned}
\end{equation}
up to terms of order one, so that
\begin{equation}
  \Sigma(\eps')=\Big(\frac12-1+\frac18\Big)\frac{1}{\eps'}+\mathcal{O}(1)=-\frac{3}{8\eps'}+\mathcal{O}(1).
\end{equation}
Using $(p^2)^{-\eps'}/\eps'=1/\eps'-\ln p^2+\mathcal{O}(\eps')$ and $(4\pi)^{-d}=K^2[1+\mathcal{O}(\eps')]$, the logarithmic term is
\begin{equation}
  \Gamma^{(2)}(p)=p^4\Big[1-\frac{(Kh)^2}{64}\ln p^2+\dots\Big].
\end{equation}
Comparing with $\Gamma^{(2)}\propto p^{4-\eta}=p^4\big[1-\tfrac\eta2\ln p^2+\dots\big]$, we find $\eta=(Kh)^2/32$. At the fixed point, $Kh^*=3\eps'/4$, this gives Eq.~\eqref{eq:eta6},
\begin{equation}
  \eta=\frac{9}{512}\eps'^2+\mathcal{O}(\eps'^3).
\end{equation}
\section{Flow equations and numerical checks}
\label{app:numerics}

In this appendix we describe how we obtain the flow equations and summarize the checks of our numerical results.

The operator basis of Eq.~\eqref{eq:ansatz} coincides with the $\ord4$ basis at an ordinary critical point, which allows us to use existing flow equations. Specifically, we use the flow equations of Ref.~\cite{Kockler:2026euo}, derived for $R_k\propto k^2$, and account for $R_k\propto k^4$ by the replacement $\pd_tR_k=W_{0,k}k^4[(4-\eta)r-2yr']$. We have performed several checks of the final FRG equations: at the Gaussian fixed point the spectrum is the canonical one for every truncation; in the odd sector the magnetic eigenvalue $y_h=(d+4-\eta)/2$ is reproduced exactly; and the $\LPAL$ spectrum agrees with the Ising LPA in $D=d/2$ dimensions, as expected.

The precision of our results is controlled by comparing different grids. For $d\ge5$ all quoted exponents agree on the grids $(48,3)$, $(56,3)$ and $(64,4)$, and $\eta$ is independent of the normalization point $\varphi_N$ of $w_1(\varphi_N)=1$. Since the numerics is most demanding near the end of the PMS path, we repeated the PMS scans there on the grid $(64,4)$: at $d=4.1$, $4.2$ ($\rW$) and $4.19$, $4.3$ ($\rE$), $\eta_{\mathrm{PMS}}$ changes in the fifth significant digit and the amplitude of the small-amplitude fold by less than $1\%$.

\bibliography{refs_lp,refs_frg}

@article{Wetterich:1992yh,
  author = "Wetterich, Christof",
  title = "{Exact evolution equation for the effective potential}",
  eprint = "1710.05815",
  archivePrefix = "arXiv",
  primaryClass = "hep-th",
  reportNumber = "HD-THEP-92-61",
  doi = "10.1016/0370-2693(93)90726-X",
  journal = "Phys. Lett. B",
  volume = "301",
  pages = "90--94",
  year = "1993",
}

@article{Morris:1994ie,
  author = "Morris, Tim R.",
  title = "{Derivative expansion of the exact renormalization group}",
  eprint = "hep-ph/9403340",
  archivePrefix = "arXiv",
  reportNumber = "CERN-TH-7203-94, SHEP-93-94-16",
  doi = "10.1016/0370-2693(94)90767-6",
  journal = "Phys. Lett. B",
  volume = "329",
  pages = "241--248",
  year = "1994",
}

@article{Litim:2000ci,
  author = "Litim, Daniel F.",
  title = "{Optimization of the exact renormalization group}",
  eprint = "hep-th/0005245",
  archivePrefix = "arXiv",
  reportNumber = "HD-THEP-00-28",
  doi = "10.1016/S0370-2693(00)00748-6",
  journal = "Phys. Lett. B",
  volume = "486",
  pages = "92--99",
  year = "2000",
}

@article{Canet:2002gs,
  author = "Canet, Leonie and Delamotte, Bertrand and Mouhanna, Dominique and
            Vidal, Julien",
  title = "{Optimization of the derivative expansion in the nonperturbative
           renormalization group}",
  eprint = "hep-th/0211055",
  archivePrefix = "arXiv",
  doi = "10.1103/PhysRevD.67.065004",
  journal = "Phys. Rev. D",
  volume = "67",
  pages = "065004",
  year = "2003",
}

@article{Canet:2003qd,
  author = "Canet, Leonie and Delamotte, Bertrand and Mouhanna, Dominique and
            Vidal, Julien",
  title = "{Nonperturbative renormalization group approach to the Ising model: A
           Derivative expansion at order partial**4}",
  eprint = "hep-th/0302227",
  archivePrefix = "arXiv",
  doi = "10.1103/PhysRevB.68.064421",
  journal = "Phys. Rev. B",
  volume = "68",
  pages = "064421",
  year = "2003",
}

@article{Balog:2019rrg,
  author = "Balog, Ivan and Chat{\'e}, Hugues and Delamotte, Bertrand and
            Marohnic, Maroje and Wschebor, Nicol{\'a}s",
  title = "{Convergence of Nonperturbative Approximations to the Renormalization
           Group}",
  eprint = "1907.01829",
  archivePrefix = "arXiv",
  primaryClass = "cond-mat.stat-mech",
  doi = "10.1103/PhysRevLett.123.240604",
  journal = "Phys. Rev. Lett.",
  volume = "123",
  number = "24",
  pages = "240604",
  year = "2019",
}

@article{DePolsi:2020pjk,
  author = "De Polsi, Gonzalo and Balog, Ivan and Tissier, Matthieu and Wschebor
            , Nicol{\'a}s",
  title = "{Precision calculation of critical exponents in the $O(N)$
           universality classes with the nonperturbative renormalization group}",
  eprint = "2001.07525",
  archivePrefix = "arXiv",
  primaryClass = "cond-mat.stat-mech",
  doi = "10.1103/PhysRevE.101.042113",
  journal = "Phys. Rev. E",
  volume = "101",
  number = "4",
  pages = "042113",
  year = "2020",
}

@article{Dupuis:2020fhh,
  author = "Dupuis, N. and Canet, L. and Eichhorn, A. and Metzner, W. and
            Pawlowski, J. M. and Tissier, M. and Wschebor, N.",
  title = "{The nonperturbative functional renormalization group and its
           applications}",
  eprint = "2006.04853",
  archivePrefix = "arXiv",
  primaryClass = "cond-mat.stat-mech",
  doi = "10.1016/j.physrep.2021.01.001",
  journal = "Phys. Rept.",
  volume = "910",
  pages = "1--114",
  year = "2021",
}

@article{Morris:1993qb,
    author = "Morris, Tim R.",
    title = "{The Exact renormalization group and approximate solutions}",
    eprint = "hep-ph/9308265",
    archivePrefix = "arXiv",
    reportNumber = "CERN-TH-6977-93, SHEP-92-93-27",
    doi = "10.1142/S0217751X94000972",
    journal = "Int. J. Mod. Phys. A",
    volume = "9",
    pages = "2411--2450",
    year = "1994"
}

@article{Berges:2000ew,
    author = "Berges, Juergen and Tetradis, Nikolaos and Wetterich, Christof",
    title = "{Nonperturbative renormalization flow in quantum field theory and statistical physics}",
    eprint = "hep-ph/0005122",
    archivePrefix = "arXiv",
    reportNumber = "MIT-CTP-2980, HD-THEP-00-26",
    doi = "10.1016/S0370-1573(01)00098-9",
    journal = "Phys. Rept.",
    volume = "363",
    pages = "223--386",
    year = "2002"
}

@article{Pawlowski:2005xe,
    author = "Pawlowski, Jan M.",
    title = "{Aspects of the functional renormalisation group}",
    eprint = "hep-th/0512261",
    archivePrefix = "arXiv",
    reportNumber = "HD-THEP-05-28",
    doi = "10.1016/j.aop.2007.01.007",
    journal = "Annals Phys.",
    volume = "322",
    pages = "2831--2915",
    year = "2007"
}

@article{Delamotte:2007pf,
    author = "Delamotte, Bertrand",
    title = "{An Introduction to the nonperturbative renormalization group}",
    eprint = "cond-mat/0702365",
    archivePrefix = "arXiv",
    doi = "10.1007/978-3-642-27320-9_2",
    journal = "Lect. Notes Phys.",
    volume = "852",
    pages = "49--132",
    year = "2012"
}

@article{Ballhausen:2003gx,
    author = "Ballhausen, H. and Berges, J. and Wetterich, C.",
    title = "{Critical phenomena in continuous dimension}",
    eprint = "hep-th/0310213",
    archivePrefix = "arXiv",
    doi = "10.1016/j.physletb.2003.12.033",
    journal = "Phys. Lett. B",
    volume = "582",
    pages = "144--150",
    year = "2004"
}

@article{Codello:2014yfa,
    author = "Codello, Alessandro and Defenu, Nicol{\'o} and D'Odorico, Giulio",
    title = "{Critical exponents of O(N) models in fractional dimensions}",
    eprint = "1410.3308",
    archivePrefix = "arXiv",
    primaryClass = "hep-th",
    doi = "10.1103/PhysRevD.91.105003",
    journal = "Phys. Rev. D",
    volume = "91",
    number = "10",
    pages = "105003",
    year = "2015"
}

@article{Defenu:2017dec,
    author = "Defenu, N. and Codello, A.",
    title = "{Scaling solutions in the derivative expansion}",
    eprint = "1711.01809",
    archivePrefix = "arXiv",
    primaryClass = "hep-th",
    doi = "10.1103/PhysRevD.98.016013",
    journal = "Phys. Rev. D",
    volume = "98",
    number = "1",
    pages = "016013",
    year = "2018"
}

@article{Kos:2014bka,
  author = "Kos, Filip and Poland, David and Simmons-Duffin, David",
  title = "{Bootstrapping Mixed Correlators in the 3D Ising Model}",
  eprint = "1406.4858",
  archivePrefix = "arXiv",
  primaryClass = "hep-th",
  doi = "10.1007/JHEP11(2014)109",
  journal = "JHEP",
  volume = "11",
  pages = "109",
  year = "2014",
}

@article{An:2016lni,
    author = "An, Xin and Mesterh{\'a}zy, David and Stephanov, Mikhail A.",
    title = "{Functional renormalization group approach to the Yang-Lee edge singularity}",
    eprint = "1605.06039",
    archivePrefix = "arXiv",
    primaryClass = "hep-th",
    doi = "10.1007/JHEP07(2016)041",
    journal = "JHEP",
    volume = "07",
    pages = "041",
    year = "2016"
}

@misc{Beretta:2026fna,
    author = "Beretta, Piero and S{\'a}nchez-Villalobos, Carlos A. and Codello, Alessandro",
    title = "{Functional Dimensional Regularization for the Lee-Yang Model}",
    eprint = "2611.03318",
    archivePrefix = "arXiv",
    primaryClass = "hep-th",
    month = "11",
    year = "2026"
}

@misc{Mullins:2026,
  author = {Mullins, Nicki and Sch{\"a}fer, Thomas and Skokov, Vladimir V.},
  note   = {unpublished, to appear}
}

@article{Hornreich:1979Ising,
  author  = {Hornreich, R. M. and Liebmann, R. and Schuster, H. G. and Selke, W.},
  title   = {{Lifshitz} points in {Ising} systems},
  journal = {Z. Phys. B},
  volume  = {35},
  pages   = {91--97},
  year    = {1979},
  doi     = {10.1007/BF01322086}
}

@article{Safari:2018Box,
  author  = {Safari, Mahmoud and Vacca, Gian Paolo},
  title   = {Uncovering novel phase structures in {$\Box^k$} scalar theories with the renormalization group},
  journal = {Eur. Phys. J. C},
  volume  = {78},
  pages   = {251},
  year    = {2018},
  eprint  = {1711.08685},
  archivePrefix = {arXiv},
  doi     = {10.1140/epjc/s10052-018-5721-4}
}

@article{Bates:1997Microemulsions,
  author  = {Bates, Frank S. and Maurer, Wayne W. and Lipic, Paul M. and Hillmyer, Marc A. and Almdal, Kristoffer and Mortensen, Kell and Fredrickson, Glenn H. and Lodge, Timothy P.},
  title   = {Polymeric bicontinuous microemulsions},
  journal = {Phys. Rev. Lett.},
  volume  = {79},
  pages   = {849--852},
  year    = {1997},
  doi     = {10.1103/PhysRevLett.79.849}
}

@article{Vorselaars:2020Channel,
  author  = {Vorselaars, Bart and Spencer, Russell K. W. and Matsen, Mark W.},
  title   = {Instability of the microemulsion channel in block copolymer-homopolymer blends},
  journal = {Phys. Rev. Lett.},
  volume  = {125},
  pages   = {117801},
  year    = {2020},
  doi     = {10.1103/PhysRevLett.125.117801}
}

@article{Pisarski2019,
  author        = {Pisarski, Robert D. and Skokov, Vladimir V. and Tsvelik, Alexei M.},
  title         = {{Fluctuations in cool quark matter and the phase diagram of quantum chromodynamics}},
  year          = {2019},
  doi           = {10.1103/physrevd.99.074025},
  journal       = {Phys. Rev. D},
  volume        = {99},
  pages         = {074025},
  eprint        = {1801.08156},
  archivePrefix = {arXiv}
}

@article{Pisarski2021,
  author        = {Pisarski, Robert D. and Rennecke, Fabian},
  title         = {{Signatures of Moat Regimes in Heavy-Ion Collisions}},
  year          = {2021},
  doi           = {10.1103/physrevlett.127.152302},
  journal       = {Phys. Rev. Lett.},
  volume        = {127},
  pages         = {152302},
  eprint        = {2103.06890},
  archivePrefix = {arXiv}
}

@article{Schindler2021,
  author        = {Schindler, Moses A. and Schindler, Stella T. and Ogilvie, Michael C.},
  title         = {{$\mathcal{PT}$ symmetry, pattern formation, and finite-density QCD}},
  year          = {2021},
  doi           = {10.1088/1742-6596/2038/1/012022},
  journal       = {J. Phys. Conf. Ser.},
  volume        = {2038},
  pages         = {012022},
  eprint        = {2106.07092},
  archivePrefix = {arXiv}
}

@article{Rennecke2023,
  author        = {Rennecke, Fabian and Pisarski, Robert D. and Rischke, Dirk H.},
  title         = {{Particle interferometry in a moat regime}},
  year          = {2023},
  doi           = {10.1103/physrevd.107.116011},
  journal       = {Phys. Rev. D},
  volume        = {107},
  pages         = {116011},
  eprint        = {2301.11484},
  archivePrefix = {arXiv}
}

@article{Nussinov2025,
  author        = {Nussinov, Zohar and Ogilvie, Michael C. and Pannullo, Laurin and Pisarski, Robert D. and Rennecke, Fabian and Schindler, Stella T. and Winstel, Marc},
  title         = {{Dilepton Production from Moaton Quasiparticles}},
  year          = {2025},
  doi           = {10.1103/1f8w-p4m4},
  journal       = {Phys. Rev. Lett.},
  volume        = {135},
  pages         = {101904},
  eprint        = {2410.22418},
  archivePrefix = {arXiv}
}

@article{Fu2025,
  author        = {Fu, Wei-jie and Pawlowski, Jan M. and Pisarski, Robert D. and Rennecke, Fabian and Wen, Rui and Yin, Shi},
  title         = {{QCD moat regime and its real-time properties}},
  year          = {2025},
  doi           = {10.1103/physrevd.111.094026},
  journal       = {Phys. Rev. D},
  volume        = {111},
  pages         = {094026},
  eprint        = {2412.15949},
  archivePrefix = {arXiv}
}

@article{Nickel2009,
  author        = {Nickel, Dominik},
  title         = {{How Many Phases Meet at the Chiral Critical Point?}},
  year          = {2009},
  doi           = {10.1103/physrevlett.103.072301},
  journal       = {Phys. Rev. Lett.},
  volume        = {103},
  pages         = {072301},
  eprint        = {0902.1778},
  archivePrefix = {arXiv}
}

@article{Hornreich:1975zz,
  author  = {Hornreich, R. M. and Luban, M. and Shtrikman, S.},
  title   = {Critical Behavior at the Onset of k-Space Instability on the lambda Line},
  journal = {Phys. Rev. Lett.},
  volume  = {35},
  pages   = {1678},
  year    = {1975},
  doi     = {10.1103/PhysRevLett.35.1678}
}

@article{Diehl:2002ActaPhysSlov,
  author  = {Diehl, H. W.},
  title   = {Critical behavior at $m$-axial {Lifshitz} points},
  journal = {Acta Phys. Slov.},
  volume  = {52},
  number  = {4},
  pages   = {271--283},
  year    = {2002},
  eprint  = {cond-mat/0205284},
  archivePrefix = {arXiv},
  primaryClass  = {cond-mat.stat-mech}
}

@article{Shpot:2001NPB,
  author  = {Shpot, M. and Diehl, H. W.},
  title   = {Two-loop renormalization-group analysis of critical behavior at m-axial Lifshitz points},
  journal = {Nucl. Phys. B},
  volume  = {612},
  pages   = {340},
  year    = {2001},
  eprint  = {cond-mat/0106105},
  doi     = {10.1016/S0550-3213(01)00309-1}
}

@article{Diehl:2002JPA,
  author  = {Diehl, H. W. and Shpot, M.},
  title   = {Critical, crossover, and correction to scaling exponents for isotropic {Lifshitz} points to order $(8-d)^2$},
  journal = {J. Phys. A},
  volume  = {35},
  pages   = {6249},
  year    = {2002},
  eprint  = {cond-mat/0204267},
  doi     = {10.1088/0305-4470/35/30/303}
}

@article{Bonanno:2014yia,
  author  = {Bonanno, Alfio and Zappal\`a, Dario},
  title   = {Isotropic Lifshitz critical behavior from the functional renormalization group},
  journal = {Nucl. Phys. B},
  volume  = {893},
  pages   = {501},
  year    = {2015},
  eprint  = {1412.7046},
  doi     = {10.1016/j.nuclphysb.2015.02.013}
}

@article{Zappala:2017vjy,
  author  = {Zappal\`a, Dario},
  title   = {Isotropic Lifshitz point in the O(N) theory},
  journal = {Phys. Lett. B},
  volume  = {773},
  pages   = {213},
  year    = {2017},
  eprint  = {1703.00791},
  doi     = {10.1016/j.physletb.2017.08.051}
}

@article{Zappala:2018U1,
  author  = {Zappal\`a, Dario},
  title   = {Indications of isotropic {Lifshitz} points in four dimensions},
  journal = {Phys. Rev. D},
  volume  = {98},
  pages   = {085005},
  year    = {2018},
  doi     = {10.1103/PhysRevD.98.085005},
  eprint  = {1806.00043},
  archivePrefix = {arXiv},
  primaryClass  = {hep-th}
}

@article{Zdybel:2021PRA,
  author  = {Zdybel, Piotr and Homenda, Mateusz and Chlebicki, Andrzej and Jakubczyk, Pawe{\l}},
  title   = {Stability of the {Fulde-Ferrell-Larkin-Ovchinnikov} states in anisotropic systems and critical behavior at thermal $m$-axial {Lifshitz} points},
  journal = {Phys. Rev. A},
  volume  = {104},
  pages   = {063317},
  year    = {2021},
  doi     = {10.1103/PhysRevA.104.063317},
  eprint  = {2109.00631},
  archivePrefix = {arXiv},
  primaryClass  = {cond-mat.quant-gas}
}

@article{Bonanno:2025LR,
  author  = {Bonanno, Alfio M. and Haridev, S. R. and Narain, Gaurav},
  title   = {{RG} studies of scalar-field models of long-range interactions},
  journal = {Phys. Rev. D},
  volume  = {113},
  pages   = {045021},
  year    = {2026},
  doi     = {10.1103/tfqd-hvmy},
  eprint  = {2511.22666},
  archivePrefix = {arXiv},
  primaryClass  = {hep-th}
}

@article{Muller:2005AdvPolym,
  author  = {M\"uller, Marcus and Schmid, Friederike},
  title   = {Incorporating fluctuations and dynamics in self-consistent field theories for polymer blends},
  journal = {Adv. Polym. Sci.},
  volume  = {185},
  pages   = {1--58},
  year    = {2005},
  eprint  = {cond-mat/0501076},
  doi     = {10.1007/b136794}
}

@article{Schwahn:1999PRL,
  title     = {Crossover from {3D} {Ising} to Isotropic {Lifshitz} Critical Behavior in a Mixture of a Homopolymer Blend and Diblock Copolymer},
  author    = {Schwahn, Dietmar and Mortensen, Kell and Frielinghaus, Henrich and Almdal, Kristoffer},
  journal   = {Phys. Rev. Lett.},
  volume    = {82},
  issue     = {25},
  pages     = {5056--5059},
  year      = {1999},
  month     = {Jun},
  publisher = {American Physical Society},
  doi       = {10.1103/PhysRevLett.82.5056},
  url       = {https://link.aps.org/doi/10.1103/PhysRevLett.82.5056}
}

@article{Brazovskii:1975,
  author  = {Brazovskii, S. A.},
  title   = {Phase transition of an isotropic system to a nonuniform state},
  journal = {Sov. Phys. JETP},
  volume  = {41},
  pages   = {85},
  year    = {1975}
}

@article{Essafi:2012EPL,
  author  = {Essafi, K. and Kownacki, J.-P. and Mouhanna, D.},
  title   = {Nonperturbative renormalization group approach to {Lifshitz} critical behaviour},
  journal = {EPL},
  volume  = {98},
  pages   = {51002},
  year    = {2012},
  doi     = {10.1209/0295-5075/98/51002},
  eprint  = {1202.5946},
  archivePrefix = {arXiv},
  primaryClass  = {cond-mat.stat-mech}
}

@article{Bervillier:2004PLA,
  author  = {Bervillier, C.},
  title   = {Exact renormalization group equation for the {Lifshitz} critical point},
  journal = {Phys. Lett. A},
  volume  = {331},
  pages   = {110--116},
  year    = {2004},
  doi     = {10.1016/j.physleta.2004.07.069},
  eprint  = {hep-th/0405027},
  archivePrefix = {arXiv},
  primaryClass  = {hep-th}
}

@misc{Kockler:2026euo,
  author  = {Kockler, Konrad and Pawlowski, Jan M. and Skokov, Vladimir V.},
  title   = {Yang-Lee edge singularity at {O}($\partial^4$) from the functional renormalization group: revised analysis},
  year    = {2026},
  eprint  = {2611.14206},
  archivePrefix = {arXiv},
  primaryClass  = {hep-th}
}

@article{Stevenson:1981vj,
  author  = {Stevenson, P. M.},
  title   = {Optimized Perturbation Theory},
  journal = {Phys. Rev. D},
  volume  = {23},
  pages   = {2916},
  year    = {1981},
  doi     = {10.1103/PhysRevD.23.2916}
}

@article{Kaplan:2009kr,
  author  = {Kaplan, David B. and Lee, Jong-Wan and Son, Dam T. and Stephanov, Mikhail A.},
  title   = {Conformality Lost},
  journal = {Phys. Rev. D},
  volume  = {80},
  pages   = {125005},
  year    = {2009},
  eprint  = {0905.4752},
  doi     = {10.1103/PhysRevD.80.125005}
}

@article{Borchardt:2015rxa,
  author  = {Borchardt, Julia and Knorr, Benjamin},
  title   = {Global solutions of functional fixed point equations via pseudospectral methods},
  journal = {Phys. Rev. D},
  volume  = {91},
  pages   = {105011},
  year    = {2015},
  note    = {[Erratum: Phys. Rev. D 93, 089904 (2016)]},
  eprint  = {1502.07511},
  archivePrefix = {arXiv},
  doi     = {10.1103/PhysRevD.91.105011}
}

@article{Borchardt:2016pif,
  author  = {Borchardt, Julia and Knorr, Benjamin},
  title   = {Solving functional flow equations with pseudo-spectral methods},
  journal = {Phys. Rev. D},
  volume  = {94},
  pages   = {025027},
  year    = {2016},
  eprint  = {1603.06726},
  archivePrefix = {arXiv},
  doi     = {10.1103/PhysRevD.94.025027}
}

@book{Fredrickson:2006book,
  author    = {Fredrickson, Glenn H.},
  title     = {The Equilibrium Theory of Inhomogeneous Polymers},
  publisher = {Oxford University Press},
  address   = {Oxford},
  year      = {2006},
  doi       = {10.1093/acprof:oso/9780198567295.001.0001}
}

@article{Broseta:1990JCP,
  author  = {Broseta, D. and Fredrickson, G. H.},
  title   = {Phase equilibria in copolymer/homopolymer ternary blends: Molecular weight effects},
  journal = {J. Chem. Phys.},
  volume  = {93},
  pages   = {2927},
  year    = {1990},
  doi     = {10.1063/1.458877}
}

@article{Pisarski:2012bj,
  author        = {Pisarski, Robert D. and Skokov, Vladimir V.},
  title         = {{Gross-Witten-Wadia transition in a matrix model of deconfinement}},
  journal       = {Phys. Rev. D},
  volume        = {86},
  pages         = {081701},
  year          = {2012},
  doi           = {10.1103/PhysRevD.86.081701},
  eprint        = {1206.1329},
  archivePrefix = {arXiv},
  primaryClass  = {hep-th}
}

@article{Brezin:1976PRL,
  author  = {Br{\'e}zin, E. and Zinn-Justin, J.},
  title   = {Renormalization of the Nonlinear $\sigma$ Model in $2+\epsilon$ Dimensions---Application to the Heisenberg Ferromagnets},
  journal = {Phys. Rev. Lett.},
  volume  = {36},
  pages   = {691--694},
  year    = {1976},
  doi     = {10.1103/PhysRevLett.36.691}
}

@article{Wallace:1979PRL,
  author  = {Wallace, D. J. and Zia, R. K. P.},
  title   = {Euclidean Group as a Dynamical Symmetry of Surface Fluctuations: The Planar Interface and Critical Behavior},
  journal = {Phys. Rev. Lett.},
  volume  = {43},
  pages   = {808--812},
  year    = {1979},
  doi     = {10.1103/PhysRevLett.43.808}
}

@article{Grest:1978PRB,
  author  = {Grest, G. S. and Sak, J.},
  title   = {Low-temperature renormalization group for the {L}ifshitz point},
  journal = {Phys. Rev. B},
  volume  = {17},
  pages   = {3607--3610},
  year    = {1978},
  doi     = {10.1103/PhysRevB.17.3607}
}

@article{Leite:2005PRB,
  author  = {Leite, Marcelo M.},
  title   = {Critical behavior of generic competing systems},
  journal = {Phys. Rev. B},
  volume  = {72},
  pages   = {224432},
  year    = {2005},
  eprint  = {cond-mat/0502136},
  doi     = {10.1103/PhysRevB.72.224432}
}

\end{document}